\documentclass[trackchanges]{aastex701}

\usepackage{array}
\usepackage{amsmath}
\usepackage{booktabs}
\usepackage{makecell}
\usepackage{hyperref}
\usepackage{multirow}
\usepackage{tabularx}
\usepackage{colortbl} 
\definecolor{highlightcyan}{RGB}{153, 217, 234}
\usepackage[table]{xcolor}
\usepackage{graphicx} 

\begin{document}

\title{Preserved Solar Flux-Rope Cores in Magnetic Clouds: Identification and Winding-Density Signatures}

\author[orcid=0000-0002-6740-2659,gname=Ake,sname='Zhao']{Ake Zhao}
\affiliation{College of Physics and Electric Information, Luoyang Normal University, Luoyang, 471934, People's Republic of China}
\email{zzukeer@mail.ustc.edu.cn}  

\author[orcid=0000-0001-7276-3208,gname=Zhenjun,sname='Zhou']{Zhenjun Zhou}
\affiliation{School of Atmospheric Sciences, Sun Yat-sen University, Zhuhai, China}
\email[show]{zhouzhj7@mail.sysu.edu.cn} 

\author[orcid=0000-0002-8887-3919,gname=Yuming, sname='Wang']{Yuming Wang} 
\affiliation{CAS Key Laboratory of Geospace Environment, Department of Geophysics and Planetary Sciences, University of Science and Technology of China, Hefei, Anhui 230026, China}
\email{ymwang@ustc.edu.cn}

\author[orcid=0000-0003-2632-8066,gname=Hengqiang,sname='Feng']{Hengqiang Feng}
\affiliation{Institute of Space Physics, Luoyang Normal University, Luoyang, 471934, People's Republic of China}
\email{fenghq9921@163.com}

\author[orcid=0000-0003-0578-6244,gname=Long,sname='Cheng']{Long Cheng}
\affiliation{Swedish Institute of Space Physics, Uppsala, Sweden}
\email{longcheng@mail.ustc.edu.cn}

\author[orcid=0000-0001-5188-0165,gname=Qiangwei,sname='Cai']{Qiangwei Cai}
\affiliation{Institute of Space Physics, Luoyang Normal University, Luoyang, 471934, People's Republic of China}
\email{caiqiangwei@hotmail.com}

\author[gname=Yan,sname='Zhao']{Yan Zhao}
\affiliation{Institute of Space Physics, Luoyang Normal University, Luoyang, 471934, People's Republic of China}
\email{zhaoyan201707@163.com}

\author[gname=Hongbo,sname='Li']{Hongbo Li}
\affiliation{Institute of Space Physics, Luoyang Normal University, Luoyang, 471934, People's Republic of China}
\email{hbli1991@aliyun.com}

\author[orcid=0000-0002-7418-168X,gname=Zhanjun,sname='Tian']{Zhanjun Tian}
\affiliation{Institute of Space Physics, Luoyang Normal University, Luoyang, 471934, People's Republic of China}
\email{tianzhanjun@lynu.edu.cn}


\begin{abstract}
	Magnetic clouds (MCs) evolve during their propagation through the heliosphere owing to expansion, interaction with the ambient solar wind, and magnetic reconnection, making it difficult to recover the intrinsic magnetic structure of the original solar flux rope from in-situ observations. We introduce the concept of the undisturbed structure of the magnetic cloud (USOTMC), defined as the relatively preserved flux-rope core embedded within an observed MC. We develop an observation-based procedure to identify the USOTMC using magnetic-field morphology, accumulated azimuthal magnetic flux, residual azimuthal-flux imbalance, axis-direction stability, and fitting reliability. The velocity-modified Gold--Hoyle model is used only to determine the flux-rope axis orientation and construct the magnetic-cloud coordinate system, whereas the accumulated azimuthal magnetic flux and retained flux fractions are derived directly from observations. Applying the method to nine well-observed MC events, we identify a USOTMC in each event and determine the initial magnetic-cloud axis direction from stable nested retained-flux fractions. The normalized winding-density profiles of the identified USOTMCs exhibit two distinct behaviors: nearly constant profiles and decreasing profiles toward larger retained flux fractions, implying either approximately uniform or centrally concentrated winding-density distributions. These results provide new observational constraints on the intrinsic magnetic structure of solar magnetic flux ropes.
\end{abstract}



\section{Introduction}

Magnetic clouds (MCs) are large-scale interplanetary magnetic flux ropes expelled from the Sun through coronal mass ejections (CMEs) and are among the primary drivers of severe space-weather disturbances near Earth \citep{Burlaga1981,Klein1982,Zurbuchen2006}. They are typically characterized by enhanced magnetic-field strength, a smooth rotation of the magnetic-field direction, low proton temperature, and low plasma beta \citep{Burlaga1981,Klein1982}. Because MCs originate from magnetically organized coronal structures, they preserve important information on the magnetic topology established during solar eruptions and therefore provide a direct observational link between solar magnetic flux ropes and their interplanetary counterparts. Reliable reconstruction of their intrinsic magnetic structure is consequently essential for understanding the formation, evolution, and geoeffectiveness of solar magnetic flux ropes.

During their propagation through interplanetary space, however, magnetic flux ropes continue to evolve under the influence of the ambient solar-wind environment. Their magnetic structures may be modified through large-scale expansion, interaction with the surrounding solar wind, and magnetic reconnection with the ambient interplanetary magnetic field \citep{Manchester2017,Dasso2006,Ruffenach2015}. Consequently, the magnetic configuration observed in situ at 1 AU does not necessarily represent the original solar magnetic flux rope formed in the corona. This evolution poses a fundamental challenge to studies that seek to infer the intrinsic magnetic properties of solar flux ropes solely from interplanetary observations: to what extent does an observed magnetic cloud still preserve the magnetic structure established at its solar source?

Nevertheless, the interplanetary evolution of an MC does not necessarily erase all information on its solar origin. Since expansion, interaction with the ambient solar wind, and magnetic reconnection are expected to affect the outer part of the flux rope more directly than its interior, a relatively well-preserved core may remain embedded within the observed MC. We refer to this structure as the \emph{undisturbed structure of the magnetic cloud} (USOTMC). 
Previous studies by \citet{Davies2021} and \citet{Farrugia2023} identified a relatively unperturbed portion of an interplanetary magnetic flux rope, referred to as the unperturbed magnetic flux rope (UMFR). Motivated by these studies, we define the USOTMC as the portion of an observed MC that best preserves the magnetic configuration of the original solar flux rope.
The term ``undisturbed'' in our work is used in a relative sense: the USOTMC is not assumed to be completely unaffected by interplanetary propagation, but is taken to be the portion of the observed MC that best preserves the magnetic configuration of the original solar flux rope. If such a structure can be identified from in-situ observations, it would provide a more appropriate reference structure for recovering the intrinsic magnetic properties of solar magnetic flux ropes.

A variety of techniques have been developed to infer the magnetic structure of MCs from in-situ observations. These include minimum variance analysis (MVA) for estimating the flux-rope axis direction \citep{Sonnerup1967,Bothmer1998}, as well as analytical flux-rope fitting models such as the Lundquist force-free model \citep{Lundquist1951,Lepping1990,Wang2015} and the Gold--Hoyle (GH) model \citep{Gold1960,Hu2015,Wang2016}. These methods have played an important role in determining the axis orientation, impact parameter, and magnetic configuration of interplanetary flux ropes. However, most reconstructions are performed over a prescribed MC interval and therefore inevitably depend on the adopted front and rear boundaries. If the outer part of an MC has been modified by expansion, interaction, or magnetic reconnection during propagation, a reconstruction based on the entire observed interval may mix the preserved solar flux-rope core with the evolved peripheral structure. This limitation motivates an identification procedure that first isolates the most preserved portion of the MC before its intrinsic magnetic properties are examined.

In this work, we develop an observation-based framework to identify the USOTMC embedded within an observed magnetic cloud and to use it as a reference structure for investigating the intrinsic magnetic properties of interplanetary flux ropes. The procedure first uses the velocity-modified GH model to determine the flux-rope axis orientation and to construct the magnetic-cloud coordinate system. The candidate USOTMC boundaries are then selected and adjusted according to the observed magnetic-field morphology, the residual azimuthal-flux imbalance, and the geometrical stability of the fitted axis direction over a series of nested retained flux fractions. It should be emphasized that the accumulated azimuthal magnetic flux, the residual flux imbalance, and the retained flux fractions are all calculated directly from the in-situ observations; the GH model is used only to provide the geometrical framework for the analysis. Applying this method to nine well-observed MC events, we identify the corresponding USOTMCs, determine the initial magnetic-cloud axis direction (IMCAD), and examine the normalized winding-density profiles within the preserved structures, which are closely related to previous studies of twist profiles in interplanetary magnetic clouds \citep{Wang2016,Zhao2018}. The results reveal two types of winding-density behavior, suggesting that the preserved cores of interplanetary flux ropes may exhibit either nearly uniform or centrally concentrated winding-density distributions.

The remainder of this paper is organized as follows. Section~\ref{sec:method} describes the event selection and the identification methodology. Section~\ref{sec:results} presents representative examples and statistical results. Section~\ref{sec:discussion} discusses the physical implications of the identified USOTMCs, and Section~\ref{sec:summary} summarizes the main conclusions.

\section{Event Selection and Methodology}
\label{sec:method}

\subsection{Event Selection and Data}
\label{subsec:data}

The objective of this study is to identify the preserved solar flux-rope core embedded within observed MCs. We first examined MC events with well-defined front and rear boundaries and then selected nine events that exhibit clear flux-rope signatures. The selection was based on the following observational criteria: (1) the magnetic-field strength is enhanced relative to the surrounding solar wind; (2) the magnetic-field direction shows a large and smooth rotation; (3) the proton temperature decreases significantly within the cloud interval; and (4) the proton plasma beta decreases sharply near the leading boundary and remains generally low inside the MC, typically below unity and often below 0.1. These criteria are consistent with the classical observational definition of magnetic clouds \citep{Burlaga1981,Klein1982}.

The magnetic-field data are obtained from the Magnetic Field Investigation (MFI) instrument onboard the \textit{Wind} spacecraft \citep{Lepping1995}, and the plasma data are taken from the Solar Wind Experiment (SWE) \citep{Ogilvie1995}.
The initial MC boundaries are adopted from
the  \textit{Wind} Magnetic Cloud Catalog for events
during 1995--2012 and from the ICMECAT
catalog for events during 2013--2024, whereas those for the two illustrative examples in Section 3 are manually identified.
These boundaries serve only as the starting
intervals for the analysis and are subsequently
examined and adjusted according to the
identification procedure described below.
Since the purpose of this work is not to redefine the full MC interval but to isolate the portion that best preserves the original solar flux-rope structure, these initial boundaries are subsequently examined and adjusted according to the procedure described below.

\subsection{Identification Method}
\label{subsec:method}

The identification of the USOTMC is based on the following physical considerations. If the observed MC contains a relatively preserved solar flux-rope core, this structure should satisfy three basic requirements. First, its magnetic-field components in the MC coordinate system should retain the typical flux-rope morphology. Second, the accumulated azimuthal magnetic flux should be approximately balanced between the inbound and outbound parts of the structure. Third, the fitted flux-rope axis direction should remain stable when progressively smaller retained flux fractions are examined. The procedure used to identify such a structure is described below.

\subsubsection{Initial velocity-modified cylindrical GH Fitting and Construction of the MC Coordinate System}
\label{subsubsec:gh_coordinate}

For each event, the velocity-modified GH model  that is based on the assumption of a cylindrical geometry for a flux rope is first applied to the full MC interval defined by the catalog boundaries. This initial fitting provides the flux-rope axis orientation, the impact parameter, and the winding density of the full MC. In the present study, the GH model is used primarily to determine the geometrical configuration of the flux rope and to construct the MC coordinate system. It is not used to calculate the accumulated azimuthal magnetic flux or the residual flux imbalance.

The flux-rope axis orientation is described in the geocentric solar ecliptic (GSE) coordinate system by two angles, $\theta$ and $\phi$. Here $\theta$ is the elevation angle measured from the GSE $XY$ plane toward the positive $Z_{\rm GSE}$ direction, and $\phi$ is the azimuthal angle measured counterclockwise in the GSE $XY$ plane from the positive $X_{\rm GSE}$ direction to the projection of the flux-rope axis. The corresponding unit vector along the flux-rope axis is

\begin{equation}
	\hat{\mathbf{z}}'
	=
	(\cos\theta\cos\phi,\,
	\cos\theta\sin\phi,\,
	\sin\theta).
\end{equation}

Following the MC coordinate convention of \citet{Wang2015},
a local MC coordinate system is constructed from the
flux-rope geometry reconstructed using the velocity-modified
GH model. The unit vector $\hat{\mathbf{z}}'$ is defined
along the fitted flux-rope axis.

The impact parameter $d$ is obtained from the flux-rope geometry reconstructed by	the velocity-modified GH model fitting.	It represents the closest approach of the model-reconstructed spacecraft-crossing	path to the flux-rope axis, expressed in units of the fitted flux-rope radius $R$. A value of $|d|$ approaching zero indicates a crossing close to the flux-rope axis.

Let $\hat{\mathbf{s}}$ denote the unit vector along the
model-reconstructed spacecraft-crossing direction.
This direction is distinct from the impact parameter
and is not defined as the normalized average solar-wind
velocity. The $\hat{\mathbf{y}}'$ direction is defined as

\begin{equation}
	\hat{\mathbf{y}}' =
	\frac{\hat{\mathbf{z}}' \times \hat{\mathbf{s}}}
	{|\hat{\mathbf{z}}' \times \hat{\mathbf{s}}|},
\end{equation}
and the remaining direction is

\begin{equation}
	\hat{\mathbf{x}}' =
	\hat{\mathbf{y}}' \times \hat{\mathbf{z}}'.
\end{equation}

Thus, the $x'$-axis follows the projection of the
reconstructed spacecraft-crossing direction onto the
plane perpendicular to the flux-rope axis, consistent
with the coordinate convention of \citet{Wang2015}.

All magnetic-field and plasma velocity vectors are transformed from GSE coordinates into this MC coordinate system. In this frame, $B_{z'}$ represents the magnetic-field component along the flux-rope axis, while $B_{y'}$ is mainly associated with the azimuthal component sampled along the spacecraft trajectory. The transformed components $B_{y'}$, $B_{z'}$, and $V_{x'}$ are then used to select candidate USOTMC boundaries and to compute the accumulated azimuthal magnetic flux directly from observations.
\subsubsection{Selection of Candidate USOTMC Boundaries}
\label{subsubsec:candidate_boundary}

After the transformation into the MC coordinate system, we first inspect the observed magnetic-field morphology within the initial MC interval. A candidate USOTMC interval is required to show a clear and smooth rotation of $B_{y'}$, generally accompanied by a change of sign, while $B_{z'}$ should be relatively small near both boundaries and enhanced inside the structure. The plasma velocity component $V_{x'}$ is also examined as an auxiliary quantity to ensure that the selected interval corresponds to a coherent solar-wind structure, although it is not used as a mandatory selection criterion.

For a trial interval with start time $t_{\rm s}$ and end time $t_{\rm e}$, 
the accumulated azimuthal magnetic flux per unit axial length is calculated directly 
from the observed magnetic-field and plasma data as

\begin{equation}
	F_{y'}(t)
	=
	\int_{t_{\rm s}}^{t}
	B_{y'}(t') V_{x'}(t')\,dt' .
	\label{eq:acc_flux}
\end{equation}

Here, $V_{x'}(t)$ represents the time-dependent observed
solar-wind velocity projected onto the $x'$-axis of the
MC coordinate system. Although the reconstructed MC
coordinate system is fixed, the observed plasma velocity
may vary with time. Therefore, the time-dependent
$V_{x'}(t)$ is used to calculate the accumulated
azimuthal magnetic flux.
In practice, the integral is evaluated as a discrete sum over the observed time series. 
The accumulated azimuthal magnetic flux usually reaches its peak magnitude near the time 
when $B_{y'}$ changes sign. We define this peak value as

\begin{equation}
	F_{\rm peak}
	=
	\max_{t_{\rm s}\leq t \leq t_{\rm e}}
	\left|
	F_{y'}(t)
	\right| .
	\label{eq:fpeak}
\end{equation}

For an ideal flux-rope crossing with balanced azimuthal magnetic flux, 
$F_{y'}(t)$ should return approximately to zero at the rear boundary. 
The residual azimuthal-flux imbalance of the trial interval is therefore defined as

\begin{equation}
	I_{\rm im}
	=
	\frac{
		\left|F_{y'}(t_{\rm e})\right|
	}
	{F_{\rm peak}} .
	\label{eq:imbalance}
\end{equation}

Here $F_{y'}(t)$ denotes the accumulated azimuthal magnetic flux, whereas 
$I_{\rm im}$ is a dimensionless measure of the residual flux imbalance at the rear 
boundary. A smaller value of $I_{\rm im}$ indicates a better balance between the 
accumulated azimuthal magnetic flux in the inbound and outbound portions of the 
flux-rope crossing.

In the present study, a trial interval is considered to satisfy the azimuthal-flux 
balance requirement when

\begin{equation}
	I_{\rm im} \leq 0.02 .
	\label{eq:imbalance_threshold}
\end{equation}

If the trial interval does not satisfy this condition, the front and rear boundaries 
are adjusted iteratively within a local search window. During this process, one 
boundary is temporarily fixed while the other is shifted, and $I_{\rm im}$ is 
recalculated for each trial interval. If no acceptable interval is found, the trial 
boundaries are moved inward and the procedure is repeated. The resulting interval is 
taken as a candidate USOTMC boundary only when it satisfies both the observed 
flux-rope morphology and the condition $I_{\rm im}\leq 0.02$.

\subsubsection{Identification of the USOTMC}
\label{subsubsec:usotmc_identification}

For each candidate USOTMC interval, we further examine the geometrical stability of the fitted flux-rope axis direction using a series of nested retained flux fractions. The retained flux fraction is defined along the one-dimensional spacecraft trajectory using the accumulated azimuthal magnetic flux. Starting from the full candidate interval, progressively smaller intervals are obtained by excluding equal fractions of the outer accumulated azimuthal flux from the front and rear sides. It is worth noting that uniform shortening of the MC interval at its two ends is not expected, since $B_{y'}$ is not antisymmetric. In this study, retained flux fractions from 100\% to 40\%, with a step of 10\%, are examined.

It is important to emphasize that these retained flux fractions do not represent geometrical radii or two-dimensional cross-sectional areas of the flux rope. They are trajectory-based fractions determined from the accumulated azimuthal magnetic flux sampled by the spacecraft. For each retained fraction, the velocity-modified GH model is applied independently to the corresponding interval to obtain the fitted axis orientation and winding density. The accumulated azimuthal magnetic flux, the residual flux imbalance, and the retained flux fractions themselves are all calculated directly from the observations.

A candidate interval is accepted as the USOTMC only if it satisfies the following 
conditions. First, the magnetic-field morphology in the MC coordinate system remains 
consistent with a coherent flux-rope structure. Second, the residual azimuthal-flux 
imbalance of the candidate interval satisfies $I_{\rm im}\leq 0.02$. Third, the fitted 
axis orientations obtained from different retained flux fractions remain geometrically 
stable. Candidate intervals that show approximate flux balance but yield unstable axis directions are rejected, because such intervals cannot provide a reliable estimate of the preserved flux-rope geometry.

\subsubsection{Determination of the Initial Magnetic-Cloud Axis Direction}
\label{subsubsec:imcad}

The initial magnetic-cloud axis direction (IMCAD) is determined from the stable axis orientations obtained for the accepted USOTMC. Let $\hat{\mathbf{n}}_i$ be the fitted axis unit vector for the $i$th retained flux fraction. The mean axis direction is calculated as

\begin{equation}
	\bar{\mathbf{n}}
	=
	\frac{\sum_{i=1}^{N} \hat{\mathbf{n}}_i}
	{\left|\sum_{i=1}^{N} \hat{\mathbf{n}}_i\right|},
	\label{eq:mean_axis}
\end{equation}

where $N$ is the number of retained fractions. Before the average is taken, the signs of the axis vectors are chosen consistently with the axial magnetic-field direction. The angular deviation of each fitted axis from the mean direction is then given by

\begin{equation}
	\Delta\psi_i
	=
	\cos^{-1}
	\left(
	\hat{\mathbf{n}}_i \cdot \bar{\mathbf{n}}
	\right).
	\label{eq:axis_deviation}
\end{equation}

In this study, the axis direction is considered stable if all retained-fraction solutions have angular deviations smaller than $15^\circ$ from the mean direction. The mean direction $\bar{\mathbf{n}}$ is then adopted as the IMCAD. This definition avoids relying on a single fitted interval and provides a more robust estimate of the axis direction associated with the preserved flux-rope core.

\subsubsection{Reliability Assessment}
\label{subsubsec:reliability}

The reliability of each fitted interval is evaluated using fitting-quality parameters commonly adopted in flux-rope fitting analyses, including the correlation coefficient between the observed and fitted profiles, the confidence level of the fitting result, and the percentage of successfully fitted data points \citep{Wang2015,Wang2016}. Following the empirical criteria adopted in previous studies, a fit is considered reliable when the percentage of successfully fitted data points is larger than one third, the correlation coefficient is larger than 0.4, and the confidence level is larger than 0.9.  

These criteria are applied to the full MC interval, to the candidate USOTMC interval, and to the nested retained-fraction intervals. A candidate interval is rejected if it satisfies the flux-balance requirement but fails the fitting-quality criteria or shows unstable axis orientations over the retained flux fractions. The final USOTMC is therefore determined not by a single diagnostic, but by the joint requirements of magnetic-field morphology, residual azimuthal-flux balance, axis-direction stability, and fitting reliability.

The nine selected events and the corresponding USOTMC parameters are listed in Table~\ref{tab:event}. For each event, the table gives the full MC interval, the residual azimuthal-flux imbalance and fitting quality of the full MC, the identified USOTMC interval, the impact parameter, the retained-fraction diagnostics, the average axis orientation, and the fitting quality of the USOTMC.

\begin{figure*}[ht!]
	\plotone{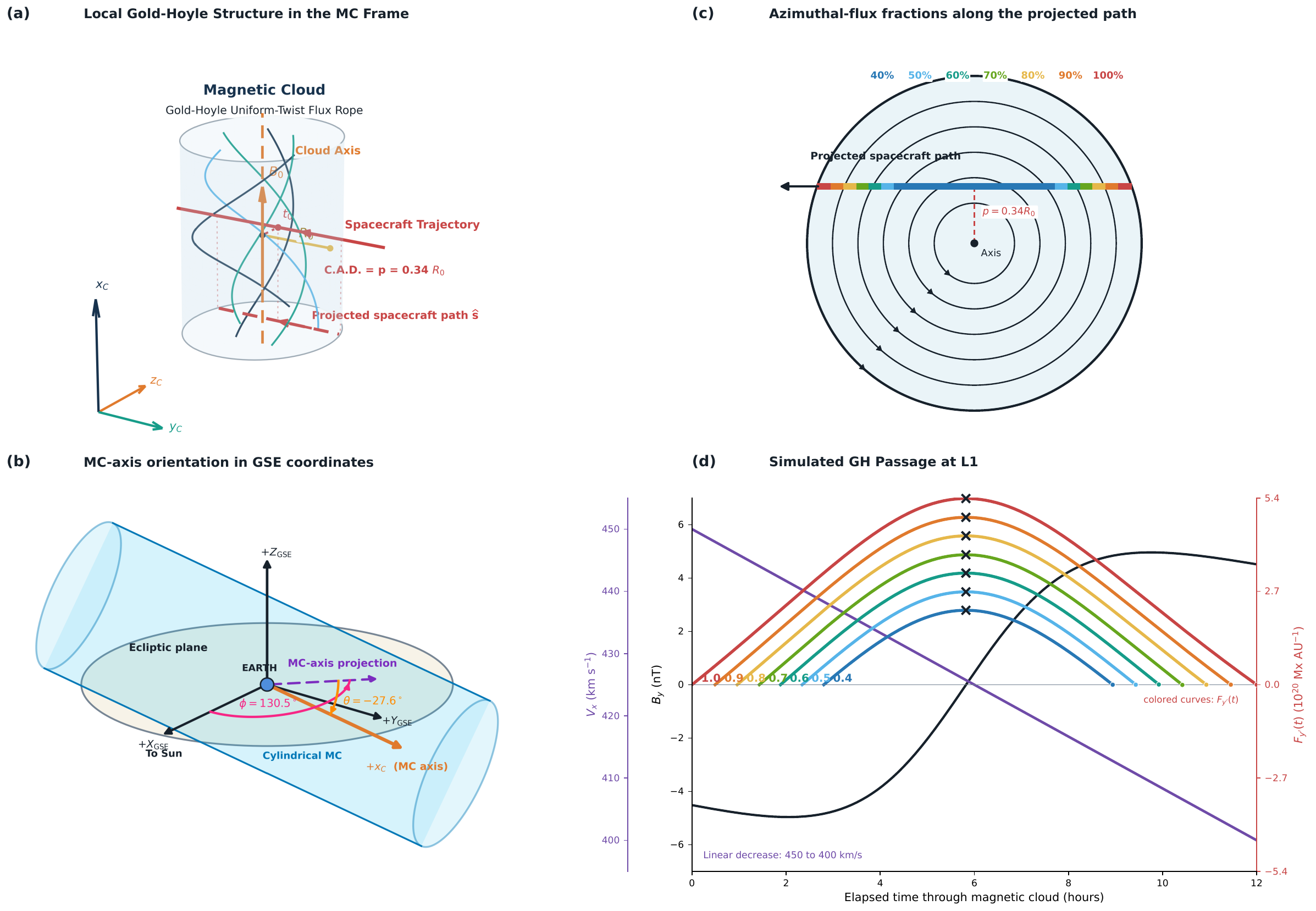}
\caption{
	Schematic overview of the magnetic-cloud geometry and analysis method.
	Panel (a) shows the local Gold--Hoyle flux-rope structure and spacecraft trajectory with $p=0.34R_0$. Here, $p$ denotes the dimensional closest-approach
	distance, and $d=p/R_0$ is the corresponding
	normalized impact parameter used in Table~\ref{tab:event}.
	Panel (b) illustrates the MC-axis orientation in GSE coordinates, with $\phi=130.5^\circ$ and $\theta=-27.6^\circ$.
	Panel (c) shows the azimuthal-flux fractions from 40\% to 100\% along the projected spacecraft path.
    Panel (d) presents the simulated $B_y$, $V_x$, and accumulated azimuthal magnetic flux $F_{y'}(t)$ for the corresponding path fractions.
	Panels (a)--(d) are constructed using the fitted parameters of the first magnetic-cloud event listed in Table~\ref{tab:event} and are intended to illustrate the analysis procedure.
}
	\label{fig:method}
\end{figure*}

Figure~\ref{fig:method} illustrates the overall identification procedure using the first event listed in Table~\ref{tab:event}. The geometrical parameters shown in Figure~\ref{fig:method}, including the axis orientation and the impact parameter, are taken from the initial GH fitting result of this event. The figure is used only to illustrate the method; the statistical results for all events are presented in Section~\ref{sec:results}.

\section{Results}
\label{sec:results}

\subsection{Representative Examples}
\label{subsec:examples}

To illustrate how the USOTMC is identified from in-situ observations, we first present two representative MC events from the selected sample. These examples are not intended to provide separate case studies, but to show how the observational signatures, the accumulated azimuthal magnetic flux, and the stability of the fitted axis direction are combined in practice.

\begin{figure}
	\centering
	\gridline{
		\fig{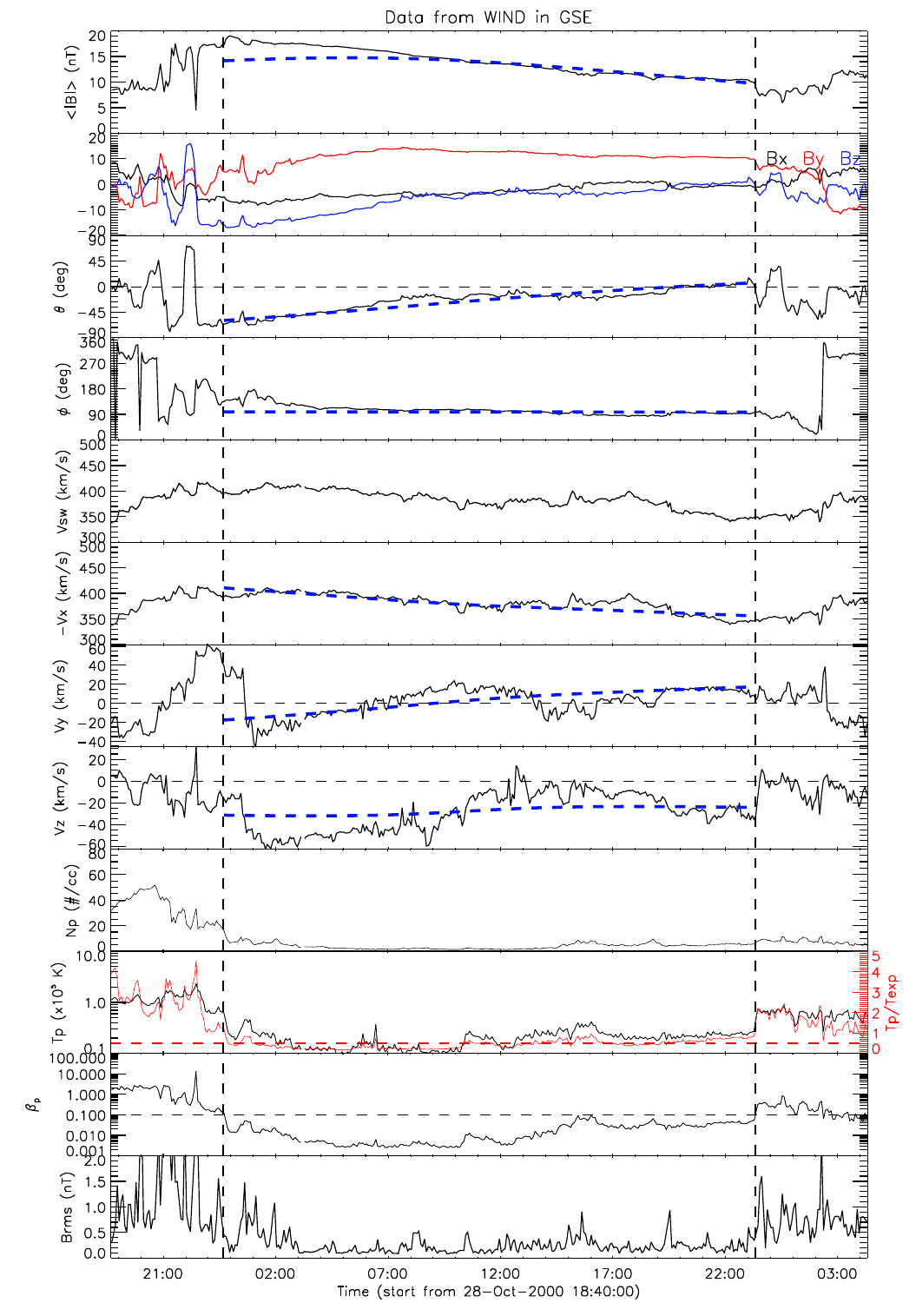}{0.55\textwidth}{(a)}
		\fig{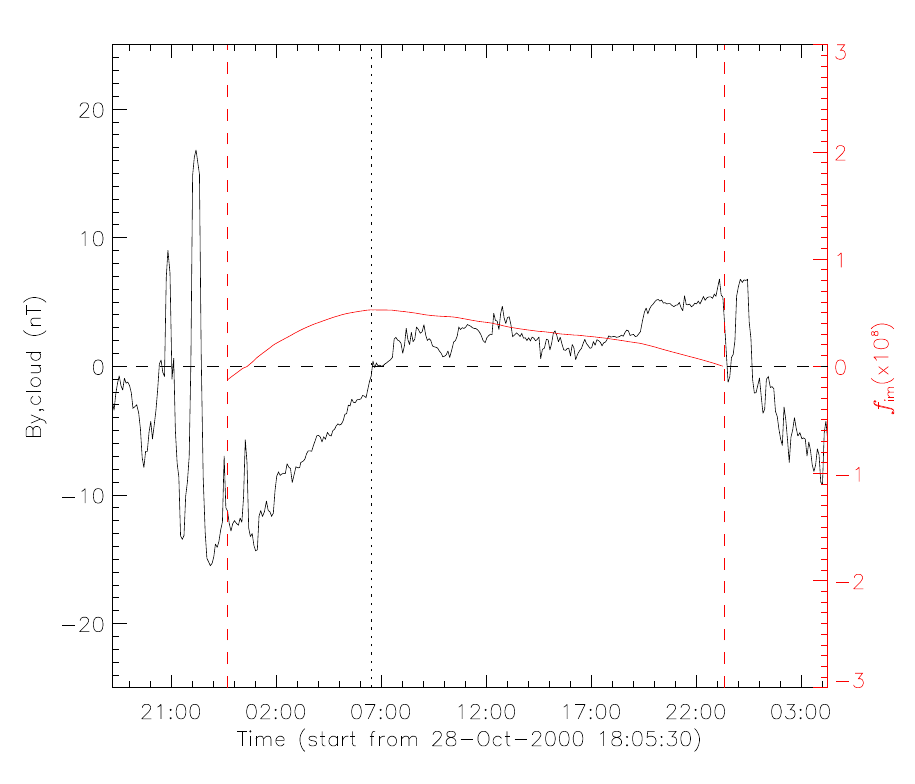}{0.4\textwidth}{(b)}
	}
	\caption{The observations of Event 1 measured by the \textit{Wind} spacecraft in the GSE frame are shown by the black solid curves in panel (a). The black dashed lines on the left and right indicate the front and rear boundaries of the MC, respectively. The blue dashed lines show the fitting results obtained from the velocity-modified GH model. From top to bottom, the panels display: the magnetic field intensity $B$, the magnetic field components $B_{x}$, $B_{y}$ and $B_{z}$; the magnetic-field elevation angle $\theta_B$ and azimuthal angle $\phi_B$; the total solar wind velocity $V_{sw}$; the velocity components $v_{x}$, $v_{y}$ and $v_{z}$; the proton density $N_{p}$; the proton temperature $T{p}$; the proton plasma $\beta_{p}$; and the root-mean-squares (RMS) values for the magnetic field $B{rms}$. The red curve in the tenth panel indicates the ratio of proton temperature to the expected temperature $T_{p}/T_{exp}$, which is calculated based on an empirical formula from \citet[][]{Lopez1986}. In panel (b), the black curve presents the $B_{y'}$ component in the MC frame, and the red curve indicates the accumulated azimuthal magnetic flux per unit axial length, $F_{y'}(t)$, while the vertical black dashed line highlights its maximum value. }
	\label{fig:event1_mc}
\end{figure}

Figure~\ref{fig:event1_mc}(a) shows the first representative event in the GSE coordinate system. The interval between the two vertical dashed lines corresponds to the initial MC interval adopted from the \textit{Wind} magnetic-cloud catalog. The event exhibits the typical signatures of an MC, including an enhanced magnetic-field strength, a smooth rotation of the magnetic-field direction, a depressed proton temperature, and a low plasma beta. The blue dashed curves show the corresponding profiles obtained from the velocity-modified GH fitting to the full MC interval. This initial fitting provides the flux-rope axis orientation and impact parameter used to construct the MC coordinate system.

After transforming the magnetic-field and plasma velocity data into the MC coordinate system, the observed $B_{y'}$ component and the accumulated azimuthal magnetic flux are examined, as shown in Figure~\ref{fig:event1_mc}(b). The $B_{y'}$ component exhibits a clear rotation and changes sign inside the cloud, indicating that the spacecraft crossed both sides of the azimuthal magnetic field. However, when the full catalog MC interval is used, the accumulated azimuthal magnetic flux does not return exactly to its initial value at the rear boundary, indicating a finite residual flux imbalance. This indicates that the full MC interval does not fully
satisfy the approximate azimuthal-flux balance expected
for a two-dimensional cylindrical flux-rope configuration.

\begin{figure}
	\centering
	
	\gridline{
		\fig{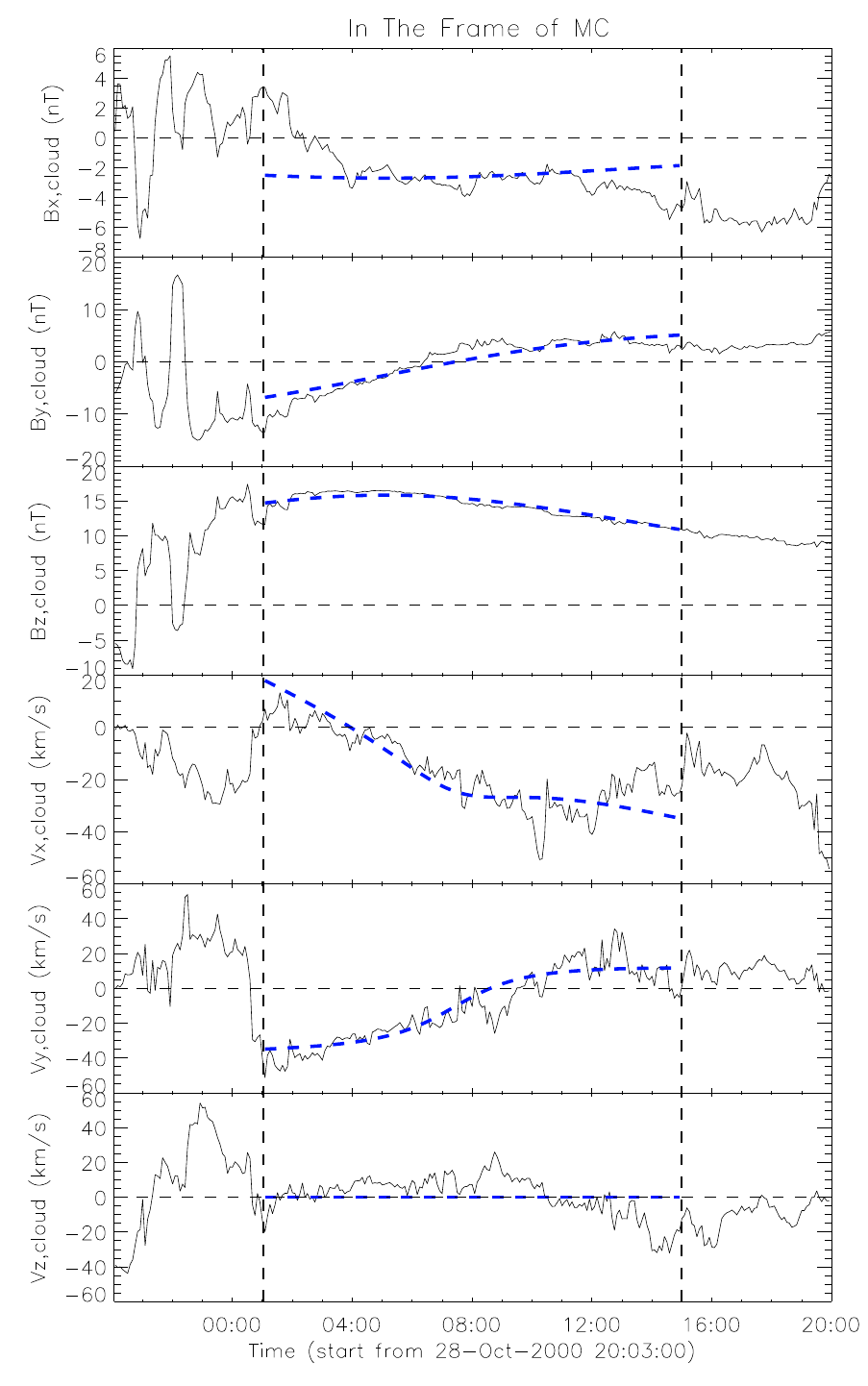}{0.55\textwidth}{(a)}
		\fig{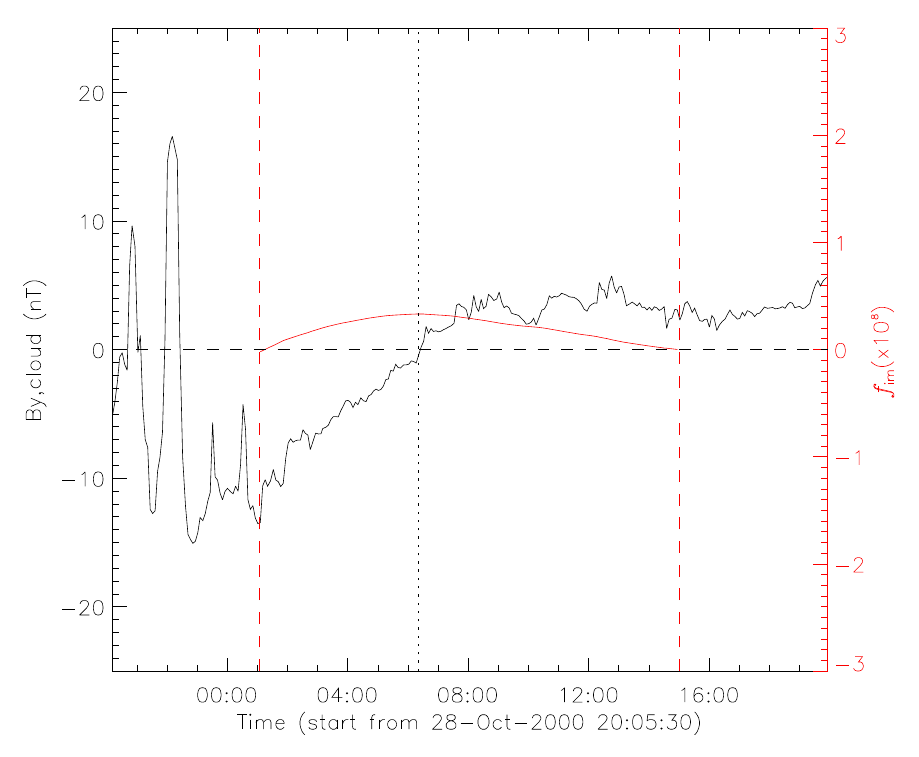}{0.4\textwidth}{(b)}
	}
	
	\caption{
		In panel (a), the black curves represent the magnetic field and plasma velocity components of Event 1 in the MC frame, while the blue dashed lines show the fitting results obtained from the velocity-modified GH model. In panel (b), the black and red curves indicate the $B_{y'}$ component and the accumulated azimuthal magnetic flux, respectively.
	}
	\label{fig:event1_usotmc}
	
\end{figure}

Figure~\ref{fig:event1_usotmc} shows the USOTMC identified within the same event. Compared with the full MC interval in Figure~\ref{fig:event1_mc}(a), the selected USOTMC in Figure~\ref{fig:event1_usotmc}(b)  retains the coherent rotation of $B_{y'}$ and the enhanced axial component $B_{z'}$, while the accumulated azimuthal magnetic flux becomes approximately balanced between the inbound and outbound portions of the structure. The velocity-modified GH model is then independently applied to the retained flux fractions from 100\% to 40\%. The fitted axis directions remain stable over these nested intervals, and their angular deviations from the mean direction are smaller than the adopted threshold of $15^\circ$. The mean axis direction is therefore adopted as the IMCAD of this event.

\begin{figure}
	\centering
	
	\gridline{
		\fig{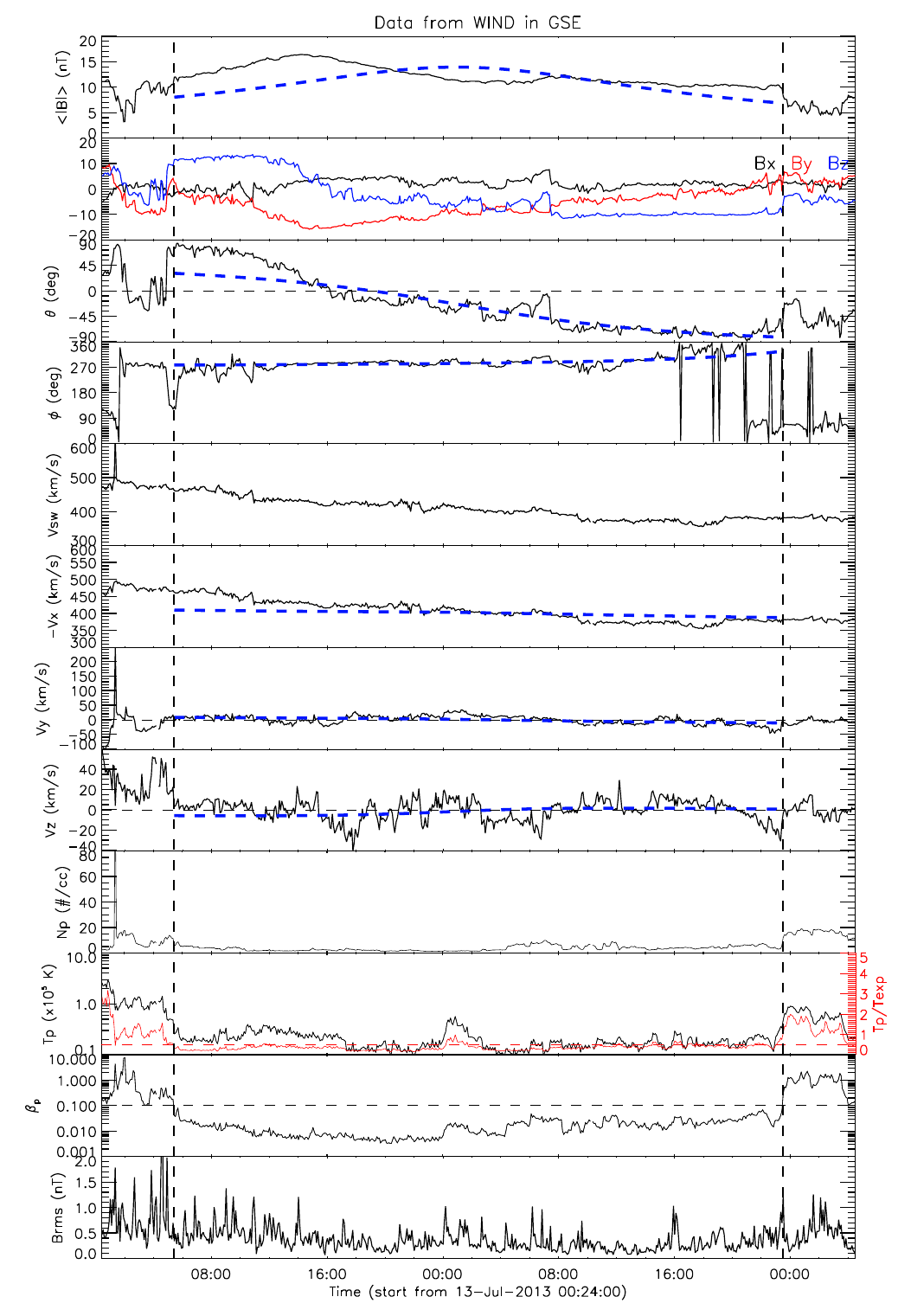}{0.55\textwidth}{(a)}
		\fig{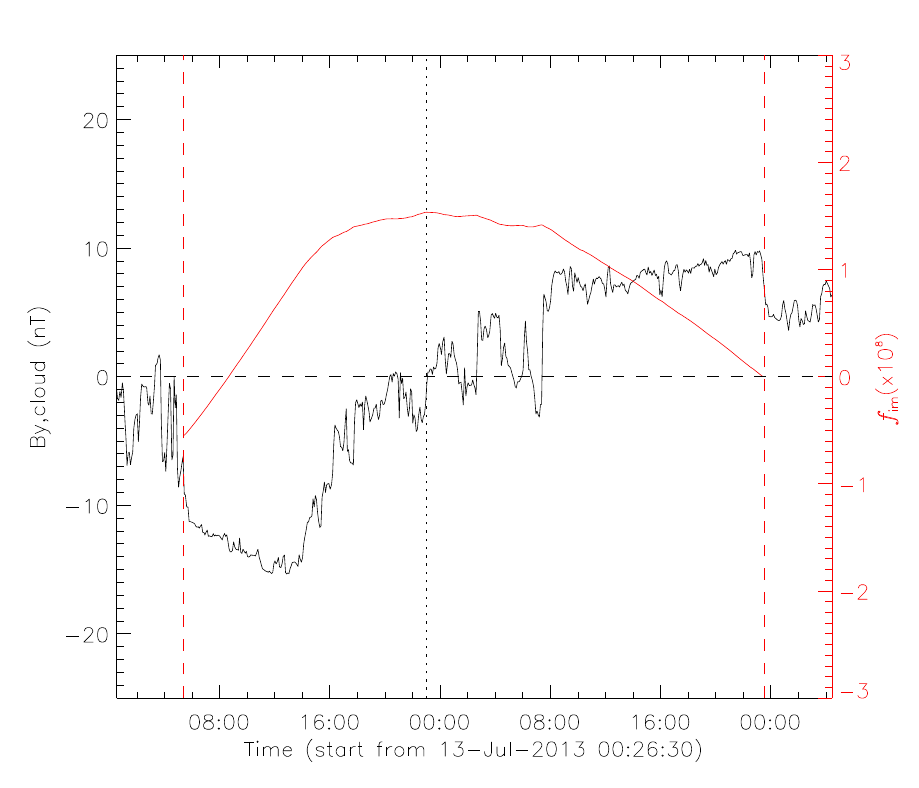}{0.4\textwidth}{(b)}
	}
	
	\caption{
		The observations of Event 2 measured by the \textit{Wind} spacecraft in the GSE frame follow the same format as Figure~\ref{fig:event1_mc}.
	}
	\label{fig:event2_mc}
	
\end{figure}

\begin{figure}
	\centering
	
	\gridline{
		\fig{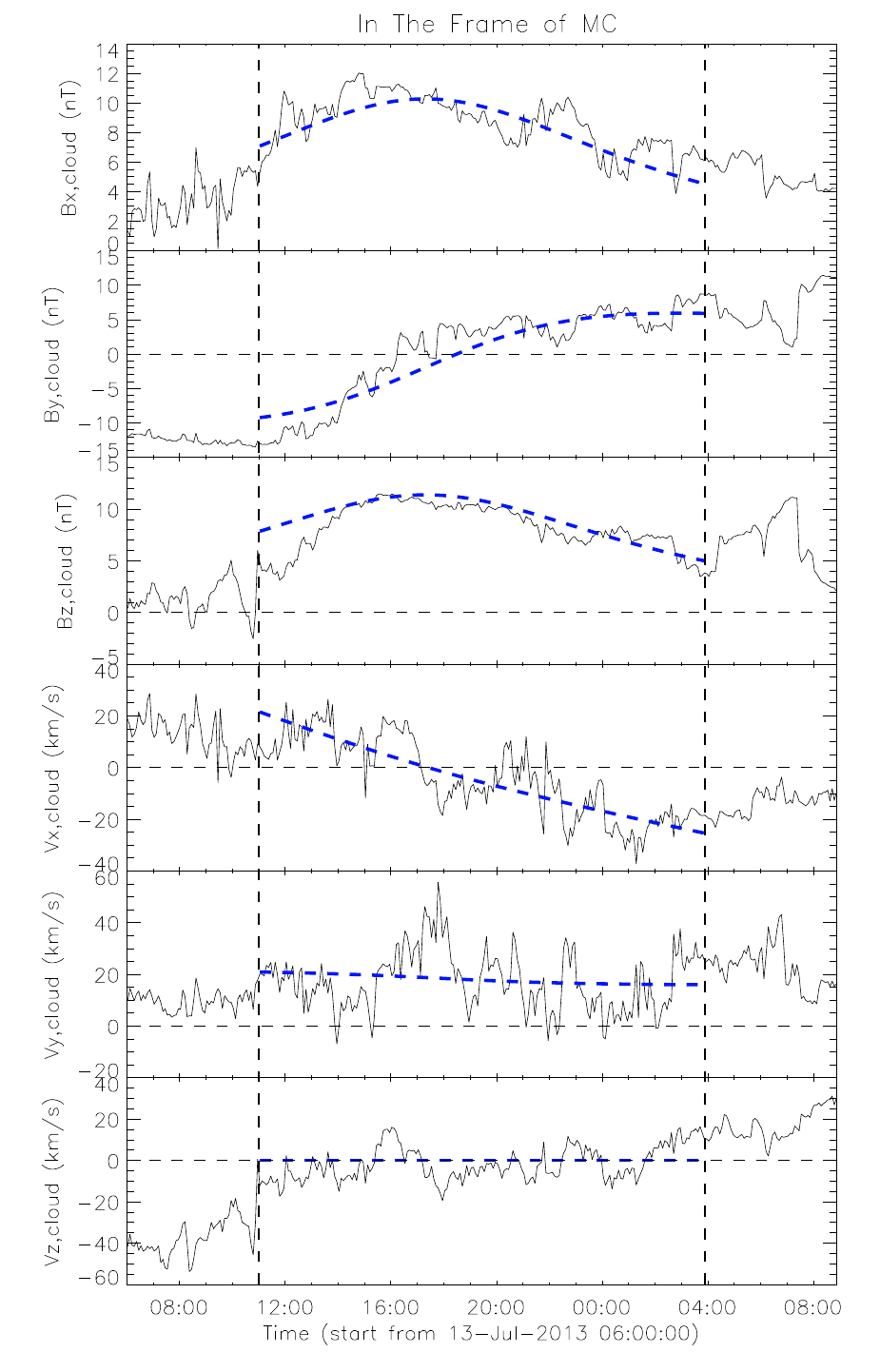}{0.55\textwidth}{(a)}
		\fig{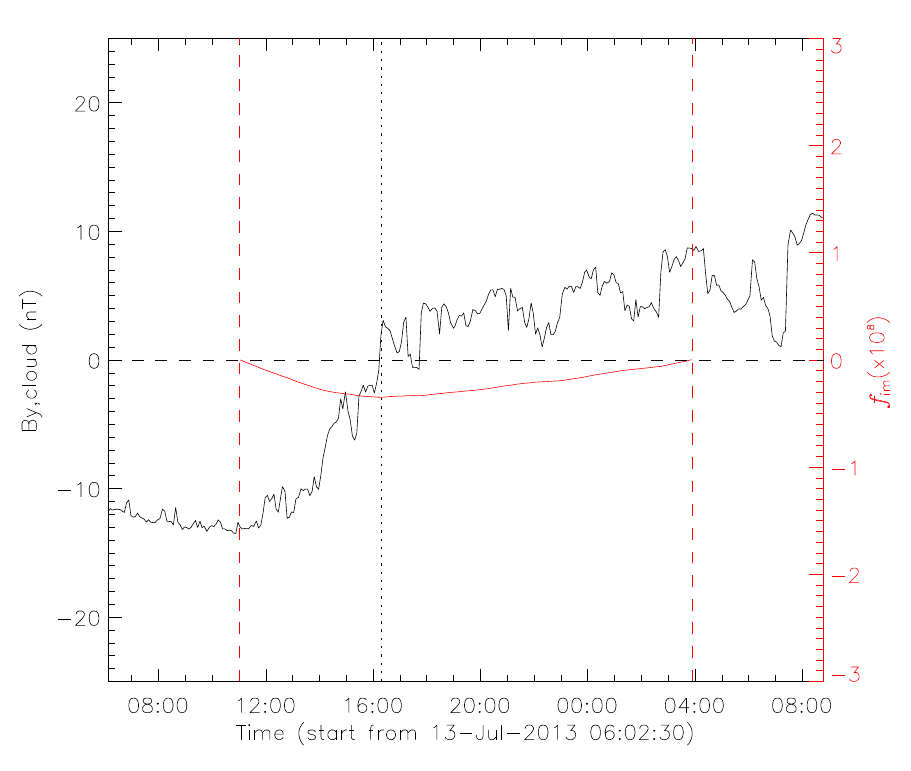}{0.4\textwidth}{(b)}
	}
	
	\caption{
		The USOTMC of Event 2 in the MC frame, following the same format as Figure~\ref{fig:event1_usotmc}.
	}
	\label{fig:event2_usotmc}
	
\end{figure}

The second representative event is shown in Figures~\ref{fig:event2_mc} and \ref{fig:event2_usotmc}. Similar to the first example, the full MC interval displays clear magnetic-cloud signatures in the GSE coordinate system, including enhanced magnetic-field strength, smooth field rotation, low proton temperature, and low plasma beta. The initial GH fitting again provides the geometrical parameters required to construct the MC coordinate system. In the MC frame, the full interval shows a well-defined rotation of $B_{y'}$, but the accumulated azimuthal magnetic flux exhibits a residual imbalance when the catalog boundaries are used.

After applying the USOTMC identification procedure, a shorter interval is selected in which the magnetic-field morphology remains consistent with a coherent flux-rope structure and the accumulated azimuthal magnetic flux becomes better balanced. The nested retained-fraction analysis further shows that the fitted axis directions are stable from 100\% to 40\% retained flux. These two examples demonstrate that the USOTMC is not obtained by simply selecting the central part of the MC, but by jointly requiring flux-rope morphology, residual azimuthal-flux balance, and geometrical stability of the fitted axis direction.

\subsection{Statistical Results}
\label{subsec:statistics}

The identification procedure described in Section~\ref{sec:method} is applied to all nine MC events listed in Table~\ref{tab:event}. For each event, a USOTMC is identified within the original catalog MC interval. The identified USOTMCs generally occupy shorter time intervals than the corresponding full MCs, but preserve the main flux-rope signatures in the MC coordinate system. In particular, the selected intervals show a clear rotation of $B_{y'}$, an enhanced axial component $B_{z'}$, and a reduced residual azimuthal-flux imbalance.

The residual azimuthal-flux imbalance is substantially smaller in the identified USOTMCs than in the corresponding full MC intervals. This indicates that the azimuthal flux distribution along the spacecraft trajectory within the selected structures is more consistent with an approximately two-dimensional (i.e., cylindrical) configuration, which is the core underlying assumption adopted throughout this analysis. The reduced imbalance also supports the interpretation that the USOTMC represents the portion of the MC that best preserves the flux-rope geometry defined by this 2D framework.
For the two representative events, the imbalance decreases from 0.17 to 0.02 for Event 1 and from 0.26 to 0.01 for Event 2 after the USOTMC boundaries are selected. The corresponding fitting residual $\chi_n$ decreases from 0.22 to 0.15 for Event 1 and from 0.31 to 0.20 for Event 2. For all accepted USOTMCs, the fitted axis directions obtained from the retained flux fractions remain within $15^\circ$ of the IMCAD, and most retained-fraction solutions show deviations smaller than $10^\circ$. This result indicates that the fitted axis direction is not controlled by a single arbitrarily selected interval, but is stable over a sequence of nested flux-rope structures.

The fitting-quality parameters also improve when the analysis is restricted to the identified USOTMCs. In most events, the normalized fitting residuals are smaller for the USOTMC interval than for the original full MC interval. This improvement is expected because the USOTMC excludes portions of the observed MC that may have been more strongly affected by interplanetary evolution. Therefore, the identified USOTMC provides a more suitable interval for examining the intrinsic magnetic properties of the preserved flux-rope core.

We then examine the winding-density profiles inferred from the nested retained flux fractions. For each event, the winding density $\tau$ obtained at a retained flux fraction $f$ is normalized by its value at the 100\% retained interval,

\begin{equation}
	\tau_{\rm n}(f)
	=
	\frac{\tau(f)}{\tau(100\%)} .
	\label{eq:normalized_tau}
\end{equation}

The normalized winding density is then fitted as a function of retained flux fraction,

\begin{equation}
	\tau_{\rm n}(f)
	=
	k f + b ,
	\label{eq:tau_slope}
\end{equation}

where $k$ is the slope of the normalized winding-density profile. Since $f$ increases from the inner retained structure toward the full USOTMC interval, the slope $k$ describes how the winding density changes when progressively more outer magnetic flux is included.

\begin{figure}[htbp]
	\centering
\includegraphics[width=\linewidth]{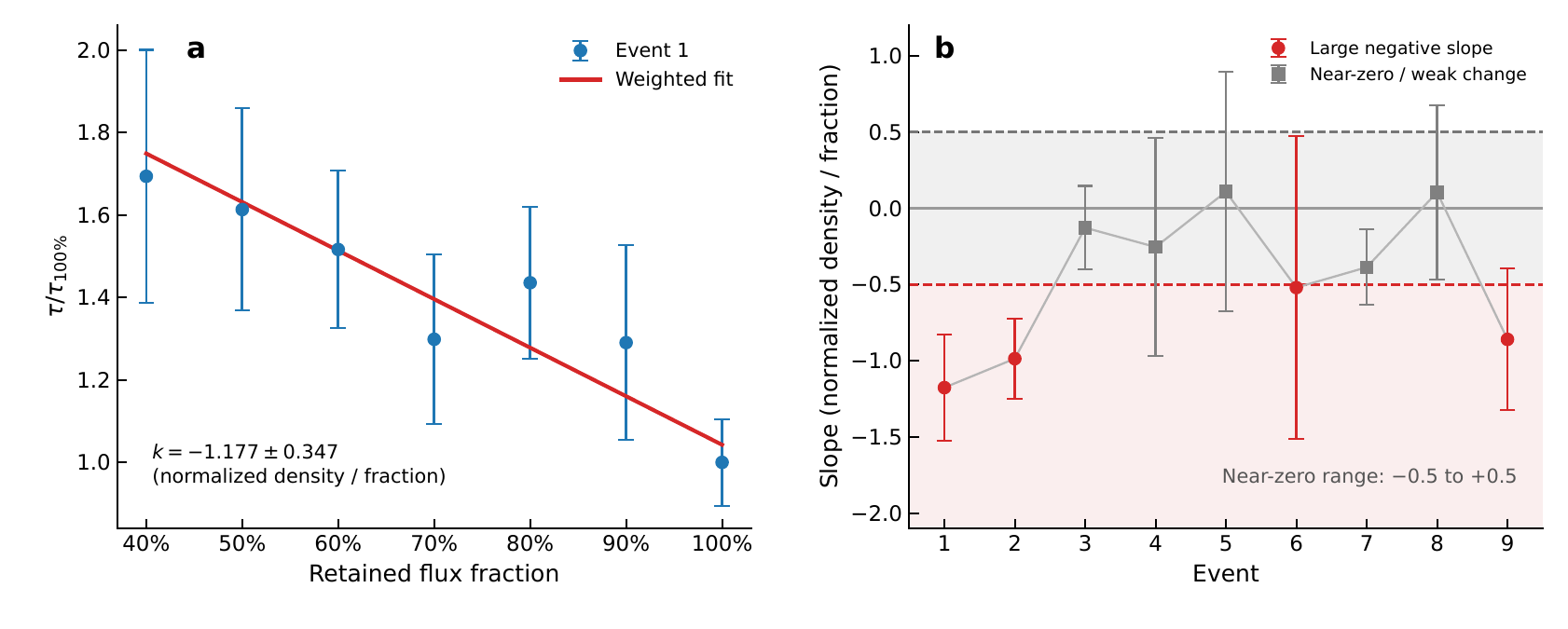}
\caption{
	(a) Weighted linear regression between the normalized winding density and the retained flux fraction for a representative event. The winding density is normalized to the value obtained at the 100\% retained flux fraction.
	(b) Slopes of the normalized winding-density profiles for all events. The gray shaded region from $-0.5$ to $+0.5$ denotes nearly constant profiles, while the red shaded region below $-0.5$ denotes decreasing profiles. The dashed red line marks the adopted classification threshold of $k=-0.5$.
}
\label{fig:winding_density}
\end{figure}

Figure~\ref{fig:winding_density} shows the normalized winding-density profiles for the selected events. Two types of behavior can be distinguished. In the first type, $\tau_{\rm n}$ remains nearly constant over the retained flux fractions, corresponding to a slope close to zero. This behavior indicates that the winding density is approximately uniform along the sampled nested flux-rope structures. In the second type, $\tau_{\rm n}$ decreases as the retained flux fraction increases, corresponding to a negative slope. This behavior indicates that the inner retained structure has a larger winding density than the outer part of the USOTMC, suggesting a centrally concentrated winding-density distribution.

These results show that the preserved flux-rope cores identified in MCs do not all exhibit the same internal winding-density profile. Some events are consistent with a nearly uniform winding density, whereas others show a clear decrease in winding density from the inner retained structure toward the outer retained flux. The physical implications of these two types of profiles are discussed in Section~\ref{sec:discussion}.

\section{Discussion}
\label{sec:discussion}

\subsection{Physical Meaning of the USOTMC}
\label{subsec:physical_meaning}

The USOTMC introduced in this work should be understood as an observation-defined preserved core embedded within an interplanetary magnetic cloud, rather than as an idealized structure that has remained completely unchanged during propagation. Interplanetary expansion, interaction with the ambient solar wind, and magnetic reconnection may affect different parts of an MC to different degrees. Therefore, the term ``undisturbed'' is used here in a relative sense. The USOTMC represents the portion of the observed MC that best satisfies the joint requirements of coherent flux-rope morphology, approximate azimuthal-flux balance, stable fitted axis direction, and reliable fitting quality.

This definition is important because the full MC interval observed at 1 AU may contain both a relatively preserved flux-rope core and outer regions that have been modified during interplanetary propagation. If the entire catalog MC interval is used directly for reconstruction, the inferred magnetic structure may be affected by these evolved peripheral regions. By contrast, the USOTMC provides a more physically meaningful reference interval for examining the intrinsic magnetic properties of the preserved flux rope.

The residual azimuthal-flux imbalance plays a central role in this identification, but it should not be interpreted alone as a complete diagnostic of the original solar structure. A small imbalance indicates that the accumulated azimuthal magnetic flux is approximately balanced along the spacecraft trajectory, which is a necessary condition for a coherent preserved flux-rope interval. However, flux balance by itself is not sufficient. For this reason, the present method also requires the magnetic-field morphology in the MC coordinate system and the geometrical stability of the fitted axis direction over the available retained flux fractions down to 40\%. The final USOTMC is therefore determined by a combination of observational and geometrical constraints rather than by a single boundary criterion.

The IMCAD obtained from the identified USOTMC is also different from the axis direction derived from a single fit to the full MC interval. In the present framework, the IMCAD is defined as the mean axis direction obtained from a sequence of nested retained flux fractions within the USOTMC. This definition reduces the dependence on any single selected interval and makes the inferred axis direction less sensitive to the outer portion of the observed MC. The stability of the fitted axis directions therefore provides an additional indication that the identified USOTMC contains a coherent preserved magnetic structure.

\subsection{Implications for Flux-rope Magnetic Structure}
\label{subsec:implications}

The normalized winding-density profiles provide new information on the internal magnetic structure of the identified USOTMCs. Since the retained flux fractions are defined using the accumulated azimuthal magnetic flux along the spacecraft trajectory, the resulting profiles should be interpreted as trajectory-based nested winding-density profiles rather than as direct two-dimensional radial profiles across the flux-rope cross section. Nevertheless, they provide useful constraints on how the winding density changes when progressively more outer magnetic flux is included in the preserved structure.

The nearly constant profiles indicate that the winding density remains approximately unchanged over the retained flux fractions. Such behavior is broadly consistent with a flux rope whose preserved core has a nearly uniform winding density, similar to the basic assumption of the Gold--Hoyle type flux rope. Previous analyses of interplanetary magnetic flux ropes have also shown that magnetic-field-line twist distributions and field-line lengths are more consistent with low- or nearly constant-twist structures than with the Lundquist model \citep{Hu2015}. In these events, the magnetic structure sampled by the spacecraft does not show a strong systematic variation of winding density from the inner retained structure to the outer retained flux within the USOTMC.

In contrast, the decreasing profiles indicate that the normalized winding density becomes smaller when more outer retained flux is included. This means that the inner retained structure has a larger winding density than the outer part of the USOTMC. Such behavior suggests a centrally concentrated winding-density distribution within the preserved flux-rope core, broadly consistent with previous observational evidence for a high-twist core and a lower-twist outer shell in an interplanetary magnetic cloud \citep{Zhao2018}. This result is physically important because it indicates that even after isolating the most preserved portion of an MC, different events may retain different internal magnetic configurations.

These two types of winding-density behavior imply that a single idealized flux-rope model may not be sufficient to describe all preserved MC cores. The Gold--Hoyle model provides a useful geometrical and fitting framework, especially for determining the axis orientation and impact parameter, but the observed normalized winding-density profiles suggest that the internal winding-density distribution may vary from event to event. Therefore, the USOTMC analysis can serve as an observational constraint for future flux-rope models that allow more flexible internal winding-density distributions.

It is also worth noting that the decreasing normalized winding-density profiles should not be directly equated with the local twist profile of a particular analytical model. The quantity examined here is the winding density inferred from GH fitting over nested retained flux fractions, normalized by the value obtained for the 100\% retained USOTMC interval. Therefore, the result reflects how the effective winding density changes over a sequence of observation-defined retained structures, rather than the exact local radial dependence of twist at every point in the flux-rope cross section.

\subsection{Limitations and Future Work}
\label{subsec:limitations}

Several limitations of the present study should be noted. First, the analysis is based on a limited sample of nine well-observed MC events. These events were selected because they have clear magnetic-cloud signatures and allow relatively reliable GH fitting. The results therefore demonstrate the applicability of the USOTMC framework to well-defined MCs, but a larger event sample is needed to determine how common the two types of winding-density profiles are.

Second, the present method relies on single-spacecraft in-situ measurements near 1 AU. A single spacecraft samples only a one-dimensional trajectory through a three-dimensional flux rope. Consequently, the retained flux fractions used in this study are trajectory-based quantities and cannot fully recover the two-dimensional or three-dimensional magnetic structure of the MC. Multi-spacecraft observations from missions such as \textit{Wind}, \textit{STEREO}, \textit{Solar Orbiter}, and \textit{Parker Solar Probe} would provide stronger constraints on the spatial structure and radial evolution of the USOTMC.

Third, although the boundary selection is guided by observational morphology, residual azimuthal-flux balance, axis stability, and fitting reliability, it still contains some degree of empirical judgment. In particular, the adopted thresholds for the angular deviation of the fitted axis direction and for the fitting-quality parameters are practical criteria rather than strict physical constants. Future studies may refine these criteria using larger statistical samples, synthetic spacecraft crossings, and numerical magnetohydrodynamic simulations.

Fourth, the present analysis does not directly trace the identified USOTMC back to its solar source region. The interpretation of the USOTMC as a preserved solar flux-rope core is based on its observational coherence and magnetic-flux balance within the MC. A more complete understanding will require connecting the in-situ USOTMC to remote-sensing observations of the associated CME, coronal magnetic-field modeling, and heliospheric propagation simulations.

Despite these limitations, the present framework provides a practical way to isolate the most preserved portion of an observed MC and to examine its internal magnetic properties. By separating the preserved core from the more strongly evolved peripheral structure, the USOTMC analysis offers a useful bridge between solar flux-rope formation and interplanetary magnetic-cloud observations.

\section{Summary}
\label{sec:summary}

In this study, we investigated whether the preserved solar flux-rope core can be identified within interplanetary magnetic clouds observed near 1 AU. To address this question, we introduced the concept of the undisturbed structure of the magnetic cloud (USOTMC) and developed an observation-based framework to identify it from in-situ magnetic-field and plasma measurements. The main results are summarized as follows.

\begin{enumerate}
	
	\item We defined the USOTMC as the portion of an observed magnetic cloud that best preserves the magnetic configuration of the original solar flux rope. The term ``undisturbed'' is used in a relative sense: the USOTMC is not assumed to be completely unaffected by interplanetary propagation, but is identified as the most coherent and best-preserved flux-rope core embedded within the observed MC.
	
	\item We developed an identification procedure based on magnetic-field morphology in the MC coordinate system, residual azimuthal-flux balance, geometrical stability of the fitted axis direction, and fitting reliability. The velocity-modified GH model is used to determine the flux-rope axis orientation and to construct the MC coordinate system. The accumulated azimuthal magnetic flux, the residual flux imbalance, and the retained flux fractions are calculated directly from the in-situ observations.
	
	\item Applying this procedure to nine well-observed MC events, we identified a USOTMC within each event. Compared with the full MC intervals, the identified USOTMCs show more balanced accumulated azimuthal magnetic flux and more stable fitted axis directions over the available retained flux fractions down to 40\%. The mean axis direction derived from these nested retained-fraction intervals is adopted as the initial magnetic-cloud axis direction (IMCAD).
	
	\item The normalized winding-density profiles inferred from the identified USOTMCs show two distinct types of behavior. In some events, the normalized winding density remains nearly constant over the retained flux fractions, suggesting an approximately uniform winding-density distribution within the preserved structure. In other events, the normalized winding density decreases as more outer retained flux is included, indicating a centrally concentrated winding-density distribution.
	
\end{enumerate}

These results suggest that the preserved cores of interplanetary magnetic flux ropes can be isolated from in-situ MC observations and used to investigate their intrinsic magnetic properties. The USOTMC framework provides a practical way to separate the relatively preserved flux-rope core from the more strongly evolved peripheral structure and offers new observational constraints on the internal magnetic configuration of solar magnetic flux ropes.

\section*{Acknowledgements}

We gratefully acknowledge the use of magnetic-field and plasma data from the \textit{Wind} spacecraft. The MC events Table~\ref{tab:event} covering 1995–2012 are obtained from the Wind Magnetic Cloud Catalog \url{https://wind.nasa.gov/mfi/mag_cloud_S1.html}, and those covering 2013–2024 are taken from the ICMECAT catalog \url{https://helioforecast.space/icmecat}. This work was supported by the National Natural Science Foundation of China (NSFC grants 41804163, 42004142 and 42274203) and the Natural Science Foundation of Henan Province (grants 252300420296 and 252300420336).
\bibliography{ref}{}
\bibliographystyle{aasjournalv7}

\begin{sidewaystable}[p]
	\centering
	
\footnotesize
\renewcommand{\arraystretch}{1.25}
\setlength{\tabcolsep}{0pt}

\caption{Parameters of retained flux fractions for the USOTMCs involved in this study.}
\label{tab:event}

\makebox[\textheight][c]{%
	\begin{minipage}{1.00\textheight}
		\centering
		\hspace*{-4.0cm}%
\scalebox{0.65}[1.00]{%
	\begin{tabular}{@{}c@{}c@{}c@{}c@{}c@{}c@{}c@{}c@{}c@{}c@{}c@{}c@{}c@{}c@{}c@{}}
				\hline
				
		\makecell[c]{No.} &
\makecell[c]{MC \\interval} & 
\makecell[c]{MC imbal} & 
\makecell[c]{$\chi_{n}$}&
\makecell[c]{USOTMC \\interval}&
\makecell[c]{d}&
\makecell[c]{100$\%$ \\AxialD\\ imbal\\$\tau$(turns/au)}&
\makecell[c]{90$\%$ \\AxialD\\ imbal\\$\tau$(turns/au)}&
\makecell[c]{80$\%$ \\AxialD\\ imbal\\$\tau$(turns/au)}&
\makecell[c]{70$\%$ \\AxialD\\ imbal\\$\tau$(turns/au)}&
\makecell[c]{60$\%$ \\AxialD\\ imbal\\$\tau$(turns/au)}&
\makecell[c]{50$\%$ \\AxialD\\ imbal\\$\tau$(turns/au)}&
\makecell[c]{40$\%$ \\AxialD\\ imbal\\$\tau$(turns/au)}&
\makecell[c]{aveA}&
\makecell[c]{$\chi_n$ USOTMC}\\ 
\hline
\makecell[c]{1} &
\makecell[c]{2000/10/28 23:40-\\2000/10/29 23:20} & 
\makecell[c]{0.17} & 
\makecell[c]{0.22} & 
\makecell[c]{2000/10/29 01:03-\\2000/10/29 15:00} & 
\makecell[c]{0.34} & 
\makecell[c]{9.8$^\circ$\\\colorbox{highlightcyan}{0.02}\\$1.24\pm0.13$} &
\makecell[c]{0.4$^\circ$\\\colorbox{highlightcyan}{0.03}\\$1.6\pm0.24$} & 
\makecell[c]{2.6$^\circ$\\\colorbox{highlightcyan}{0.01}\\$1.78\pm0.13$} & 
\makecell[c]{3.7$^\circ$\\\colorbox{highlightcyan}{0.00}\\$1.61\pm0.19$} & 
\makecell[c]{3.8$^\circ$\\\colorbox{highlightcyan}{0.00}\\$1.88\pm0.13$} & 
\makecell[c]{3.7$^\circ$\\\colorbox{highlightcyan}{0.01}\\$2.0\pm0.22$} & 
\makecell[c]{3.7$^\circ$\\\colorbox{highlightcyan}{0.04}\\$2.1\pm0.31$} & 
\makecell[c]{$\theta$=-27.6$^\circ$\\$\phi$=130.5$^\circ$} & 
\makecell[c]{0.15} \\[0.6cm]

\makecell[c]{2} &
\makecell[c]{2013/07/13 05:24-\\2013/07/14 23:31} & 
\makecell[c]{0.26} & 
\makecell[c]{0.31} & 
\makecell[c]{2013/07/13 11:00-\\2013/07/14 03:53} & 
\makecell[c]{0.61} & 
\makecell[c]{2.6$^\circ$\\\colorbox{highlightcyan}{0.01}\\$4.41\pm0.31$} & 
\makecell[c]{13.6$^\circ$\\\colorbox{highlightcyan}{0.08}\\$0.28\pm0.35$} & 
\makecell[c]{3.2$^\circ$\\\colorbox{highlightcyan}{0.02}\\$4.60\pm0.37$} & 
\makecell[c]{2.8$^\circ$\\\colorbox{highlightcyan}{0.02}\\$4.64\pm0.36$} & 
\makecell[c]{2.9$^\circ$\\\colorbox{highlightcyan}{0.02}\\$4.71\pm0.34$} & 
\makecell[c]{2.8$^\circ$\\\colorbox{highlightcyan}{0.06}\\$4.72\pm0.39$} & 
\makecell[c]{6.9$^\circ$\\\colorbox{highlightcyan}{0.03}\\$7.65\pm0.31$} & 
\makecell[c]{$\theta$=-0.7$^\circ$\\$\phi$=329.0$^\circ$} & 
\makecell[c]{0.20} \\[0.6cm]

\makecell[c]{3} &
\makecell[c]{1995/10/18 19:48-\\1995/10/20 01:18} & 
\makecell[c]{0.00} & 
\makecell[c]{0.28} & 
\makecell[c]{1995/10/18 23:30-\\1995/10/19 17:40} & 
\makecell[c]{0.39} & 
\makecell[c]{0.0$^\circ$\\\colorbox{highlightcyan}{0.02}\\$4.08\pm0.45$} & 
\makecell[c]{1.8$^\circ$\\\colorbox{highlightcyan}{0.10}\\$4.41\pm0.57$} & 
\makecell[c]{0.0$^\circ$\\\colorbox{highlightcyan}{0.01}\\$4.31\pm0.49$} & 
\makecell[c]{0.0$^\circ$\\\colorbox{highlightcyan}{0.06}\\$4.01\pm0.47$} & 
\makecell[c]{--} & 
\makecell[c]{2.0$^\circ$\\\colorbox{highlightcyan}{0.06}\\$4.71\pm0.23$} & 
\makecell[c]{4.1$^\circ$\\\colorbox{highlightcyan}{0.09}\\$4.34\pm0.54$} & 
\makecell[c]{$\theta$=-15.5$^\circ$\\$\phi$=326.8$^\circ$} & 
\makecell[c]{0.17} \\[0.6cm]

\makecell[c]{4} &
\makecell[c]{1996/07/01 17:18-\\1996/07/02 10:18} & 
\makecell[c]{0.11} & 
\makecell[c]{0.38} & 
\makecell[c]{1996/07/01 22:06-\\1996/07/02 06:30} & 
\makecell[c]{0.61} & 
\makecell[c]{0.0$^\circ$\\\colorbox{highlightcyan}{0.02}\\$12.80\pm4.37$} & 
\makecell[c]{0.3$^\circ$\\\colorbox{highlightcyan}{0.05}\\$10.2\pm2.73$} & 
\makecell[c]{0.4$^\circ$\\\colorbox{highlightcyan}{0.08}\\$13.22\pm2.44$} & 
\makecell[c]{0.4$^\circ$\\\colorbox{highlightcyan}{0.08}\\$14.18\pm2.02$} & 
\makecell[c]{--} & 
\makecell[c]{1.7$^\circ$\\\colorbox{highlightcyan}{0.02}\\$12.5\pm2.21$} & 
\makecell[c]{1.0$^\circ$\\\colorbox{highlightcyan}{0.02}\\$14.2\pm2.35$} & 
\makecell[c]{$\theta$=-5.9$^\circ$\\$\phi$=45.7$^\circ$} & 
\makecell[c]{0.19} \\[0.6cm]

\makecell[c]{5} &
\makecell[c]{1997/11/07 15:48-\\1997/11/08 04:18} &
\makecell[c]{0.05} &
\makecell[c]{0.13} &
\makecell[c]{1997/11/07 19:00-\\1997/11/08 03:30} &
\makecell[c]{0.15}  &
\makecell[c]{4.2$^\circ$\\\colorbox{highlightcyan}{0.00}\\$2.34\pm0.76$} &
\makecell[c]{1.1$^\circ$\\\colorbox{highlightcyan}{0.02}\\$2.30\pm0.63$} &
\makecell[c]{2.3$^\circ$\\\colorbox{highlightcyan}{0.01}\\$2.30\pm0.74$} &
\makecell[c]{1.4$^\circ$\\\colorbox{highlightcyan}{0.01}\\$2.30\pm0.65$} &
\makecell[c]{4.4$^\circ$\\\colorbox{highlightcyan}{0.00}\\$2.09\pm0.32$} &
\makecell[c]{1.2$^\circ$\\\colorbox{highlightcyan}{0.00}\\$2.32\pm1.04$} &
\makecell[c]{4.5$^\circ$\\\colorbox{highlightcyan}{0.03}\\$2.27\pm0.97$} &
\makecell[c]{$\theta$=41.8$^\circ$\\$\phi$=230.0$^\circ$} & 
\makecell[c]{0.13} \\[0.6cm]

\makecell[c]{6}  &
\makecell[c]{1998/06/24 16:48-\\1998/06/25 21:48} &
\makecell[c]{0.24} &
\makecell[c]{0.13} &
\makecell[c]{1998/06/25 03:50-\\1998/06/25 15:50} &
\makecell[c]{0.12} &
\makecell[c]{3.9$^\circ$\\\colorbox{highlightcyan}{0.01}\\1.29$\pm$0.55} &
\makecell[c]{3.1$^\circ$\\\colorbox{highlightcyan}{0.01}\\1.31$\pm$0.46} &
\makecell[c]{3.1$^\circ$\\\colorbox{highlightcyan}{0.02}\\1.32$\pm$0.44} &
\makecell[c]{1.0$^\circ$\\\colorbox{highlightcyan}{0.03}\\1.31$\pm$0.44} &
\makecell[c]{1.7$^\circ$\\\colorbox{highlightcyan}{0.01}\\1.25$\pm$0.39} &
\makecell[c]{2.0$^\circ$\\\colorbox{highlightcyan}{0.02}\\1.91$\pm$0.28} &
\makecell[c]{0.8$^\circ$\\\colorbox{highlightcyan}{0.04}\\1.68$\pm$0.23} &
\makecell[c]{$\theta$=54.0$^\circ$\\$\phi$=138.9$^\circ$} & 
\makecell[c]{0.15} \\[0.6cm]

\makecell[c]{7}   &
\makecell[c]{2004/07/24 12:48-\\2004/07/25 13:18} &
\makecell[c]{0.07} &
\makecell[c]{0.28} &
\makecell[c]{2004/07/24 20:48-\\2004/07/25 05:50} &
\makecell[c]{0.73} &
\makecell[c]{1.2$^\circ$\\\colorbox{highlightcyan}{0.01}\\1.83$\pm$0.14} &
\makecell[c]{2.3$^\circ$\\\colorbox{highlightcyan}{0.04}\\1.64$\pm$0.14} &
\makecell[c]{2.4$^\circ$\\\colorbox{highlightcyan}{0.03}\\1.65$\pm$0.12} &
\makecell[c]{1.2$^\circ$\\\colorbox{highlightcyan}{0.13}\\1.76$\pm$0.12} &
\makecell[c]{1.2$^\circ$\\\colorbox{highlightcyan}{0.10}\\2.19$\pm$0.18} &
\makecell[c]{1.2$^\circ$\\\colorbox{highlightcyan}{0.16}\\2.20$\pm$0.17} &
\makecell[c]{--} &
\makecell[c]{$\theta$=29.9$^\circ$\\$\phi$=133.3$^\circ$} & 
\makecell[c]{0.14} \\[0.6cm]

\makecell[c]{8}   &
\makecell[c]{2009/09/10 10:24-\\2009/09/10 16:24} &
\makecell[c]{0.03} &
\makecell[c]{0.21} &
\makecell[c]{2009/09/10 11:02-\\2009/09/10 16:24} &
\makecell[c]{0.54} &
\makecell[c]{0.5$^\circ$\\\colorbox{highlightcyan}{0.01}\\9.17$\pm$2.21} &
\makecell[c]{0.5$^\circ$\\\colorbox{highlightcyan}{0.03}\\9.28$\pm$2.12} &
\makecell[c]{0.5$^\circ$\\\colorbox{highlightcyan}{0.05}\\8.96$\pm$2.25} &
\makecell[c]{0.5$^\circ$\\\colorbox{highlightcyan}{0.05}\\8.55$\pm$1.89} &
\makecell[c]{0.5$^\circ$\\\colorbox{highlightcyan}{0.03}\\8.74$\pm$2.46} &
\makecell[c]{0.8$^\circ$\\\colorbox{highlightcyan}{0.01}\\9.16$\pm$2.59} &
\makecell[c]{1.0$^\circ$\\\colorbox{highlightcyan}{0.04}\\8.49$\pm$2.24} &
\makecell[c]{$\theta$=29.3$^\circ$\\$\phi$=119.6$^\circ$} & 
\makecell[c]{0.19} \\[0.6cm]

\makecell[c]{9}   &
\makecell[c]{2011/03/30 01:30-\\2011/03/31 16:30} &
\makecell[c]{0.09} &
\makecell[c]{0.24} &
\makecell[c]{2011/03/30 06:10-\\2011/03/31 01:27} &
\makecell[c]{0.41} &
\makecell[c]{1.8$^\circ$\\\colorbox{highlightcyan}{0.02}\\1.65$\pm$0.15} &
\makecell[c]{3.3$^\circ$\\\colorbox{highlightcyan}{0.12}\\1.57$\pm$0.13} &
\makecell[c]{5.1$^\circ$\\\colorbox{highlightcyan}{0.12}\\1.53$\pm$0.17} &
\makecell[c]{1.7$^\circ$\\\colorbox{highlightcyan}{0.11}\\1.54$\pm$0.16} &
\makecell[c]{0.6$^\circ$\\\colorbox{highlightcyan}{0.10}\\1.64$\pm$0.36} &
\makecell[c]{1.7$^\circ$\\\colorbox{highlightcyan}{0.09}\\1.48$\pm$0.37} &
\makecell[c]{7.4$^\circ$\\\colorbox{highlightcyan}{0.10}\\1.54$\pm$0.24} &
\makecell[c]{$\theta$=29.6$^\circ$\\$\phi$=142.8$^\circ$} & 
\makecell[c]{0.21} \\
				
				\hline
      \end{tabular}%
}

\vspace{2mm}

\parbox{0.98\textheight}{\footnotesize
	Note: 
	Column 1 presents the serial number of the MC; 
	Column 2 gives the interval of the MC; 
	Column 3 denotes the imbalance of the MC; 
	Column 4 indicates the fitting residual parameter; 
	Column 5 is the interval of the USOTMC; 
	Column 6 is the impact parameter. 
	The grouped columns labeled from 100\% to 40\% list, for each retained flux fraction, the angular difference between the fitted axis orientation and the average axis orientation, denoted as AxialD, the imbalance degree, denoted as imbal, and the winding density $\tau$. 
	The quantity ``imbal'' denotes the residual azimuthal-flux imbalance, $I_{\rm im}=|F_{y'}(t_{\rm e})|/F_{\rm peak}$. 
	The final two columns show the average axis orientation and the fitting residual parameter for the USOTMC when the average axis orientation is fixed during fitting. 
	The symbol "--" indicates that no reliable fitting result is available for the corresponding retained-flux fraction.
}

\end{minipage}%
}
\end{sidewaystable}

\end{document}